\documentclass[conference]{IEEEtran}  
\IEEEoverridecommandlockouts
\usepackage{amsmath,amssymb,amsfonts}
\usepackage{algorithmic}
\usepackage{graphicx}
\usepackage{textcomp}
\usepackage{xcolor}
\def\BibTeX{{\rm B\kern-.05em{\sc i\kern-.025em b}\kern-.08em
    T\kern-.1667em\lower.7ex\hbox{E}\kern-.125emX}}

\usepackage[breaklinks,hidelinks]{hyperref}
\usepackage{circledsteps}

\usepackage{caption}
\usepackage{subcaption}
\usepackage{multirow}
\usepackage{balance}

\usepackage{url}

\usepackage{soul}

\usepackage{listings}

\lstdefinestyle{rwth-style}{
    basicstyle=\ttfamily\footnotesize,
    breakatwhitespace=true,
    breaklines=true,
    captionpos=b,
    commentstyle=\color{grun},
    escapechar=\%,
    floatplacement=htb,
    frame=tb,
    framexleftmargin=15pt,
    keepspaces=true,
    keywordstyle=\color{rwth},
    language=C++,
    numbers=left,
    numbersep=8pt,
    numberstyle=\tiny\color{black-75},
    numberblanklines=true,
    showspaces=false,
    showstringspaces=false,
    showtabs=false,
    stringstyle=\color{bordeaux},
    tabsize=2,
    xleftmargin=2em,
    belowskip=-0.8\baselineskip,
}
\usepackage{enumitem}
\setlist[itemize]{noitemsep, topsep=0pt}
\setlist[enumerate]{noitemsep, topsep=0pt}

\usepackage{tikz}
\usepackage[pages=some]{background}
\usepackage[printonlyused,nolist]{acronym}
\usepackage[capitalise,nameinlink]{cleveref}
\usepackage{siunitx}
\usepackage{orcidlink}
\usepackage{xspace}

\makeatletter
\renewcommand*\AC@acs[1]{%
    \expandafter\AC@get\csname fn@#1\endcsname\@firstoftwo{#1}}
\makeatother

\usepackage[backend=biber,style=ieee,citestyle=numeric-comp,maxbibnames=6,isbn=false]{biblatex}
\AtBeginBibliography{\small}
\renewbibmacro*{doi+eprint+url}{%
    \printfield{doi}%
    \newunit\newblock%
    \iftoggle{bbx:eprint}{%
        \usebibmacro{eprint}%
    }{}%
    \newunit\newblock%
    \iffieldundef{doi}{%
        \iffieldundef{isbn}{%
            \usebibmacro{url}%
        }{%
            \printfield{isbn}%
        }%
    }{}%
}
\AtEveryBibitem{%
  \clearfield{note}%
  \clearfield{pages}%
  \clearlist{language}%
  \clearlist{publisher}%
  \clearlist{location}%
  \clearfield{series}%
  \clearlist{institution}%
}

\begin{document}

\begin{acronym}[AAPCS64]
    \acro{aapcs64}[AAPCS64]{Procedure Call Standard for the \acl{aarch64}}
    \acro{aarch64}[AArch64]{\acs{arm} 64-bit Architecture}
    \acro{ai}[AI]{Artificial Intelligence}
    \acro{aiba}[AIBA]{An Automated Intra-cycle Behavioral Analysis for SystemC-based design exploration}
    \acro{algol60}[ALGOL~60]{Algorithmic Language 1960}
    \acro{amd}[AMD]{Advanced Micro Devices}
    \acro{ams}[AMS]{Analog/Mixed-Signal}
    \acro{aoa}[AoA]{Arm-on-Arm}
    \acro{api}[API]{Application Programming Interface}
    \acro{arm}[Arm]{Advanced \acs{risc} Machines}
    \acro{asil}[ASIL]{Automotive Safety Integrity Level}
    \acro{ast}[AST]{Abstract Syntax Tree}
    \acro{avp64}[AVP64]{\acs{arm}v8 \acl{vp}}
    \acro{bar}[BAR]{Base Address Register}
    \acro{bb}[BB]{Basic Block}
    \acro{bl}[BL]{Branch-With-Link}
    \acro{bp}[BP]{Breakpoint}
    \acro{can}[CAN]{Controller Area Network}
    \acro{ci}[CI]{Continous Integration}
    \acro{cicd}[CI/CD]{Continuous Integration/Continuous Delivery}
    \acro{clint}[CLINT]{Core-Local Interrupt Controller}
    \acro{cpu}[CPU]{Central Processing Unit}
    \acro{crc}[CRC]{Cyclic Redundancy Check}
    \acro{csv}[CSV]{Character-Separated Values}
    \acro{db}[DB]{Database}
    \acro{dbt}[DBT]{Dynamic Binary Translation}
    \acro{dbms}[DBMS]{\Acl{db} Management System}
    \acro{ddr}[DDR]{Double Data Rate}
    \acro{des}[DES]{Discrete Event Simulation}
    \acro{dla}[DLA]{Deep Learning Accelerator}
    \acro{dma}[DMA]{Direct Memory Access}
    \acro{dmi}[DMI]{Direct Memory Interface}
    \acro{ds}[DS]{Developer Studio}
    \acro{dwarf}[DWARF]{Debugging With Arbitrary Record Formats}
    \acro{ecall}[ECALL]{Environment Call}
    \acro{ecu}[ECU]{Electronic Control Unit}
    \acro{eda}[EDA]{Electronic Design Automation}
    \acro{eembc}[EEMBC]{Embedded Microprocessor Benchmark Consortium}
    \acro{etrace}[etrace]{Execution Trace}
    \acro{el}[EL]{Exception Level}
    \acro{elf}[ELF]{Executable and Linkable Format}
    \acro{elog}[elog]{Execution Log}
    \acro{eret}[ERET]{Environment Return}
    \acro{esa}[ESA]{European Space Agency}
    \acro{esl}[ESL]{Electronic System Level}
    \acro{fd}[fd]{file descriptor}
    \acro{fig}[FIG]{Fault Injection in glibc}
    \acro{fmi}[FMI]{Functional Mock-up Interface}
    \acro{fmi-ls-bus}[FMI-LS-BUS]{FMI Layered Standard for Network Communication}
    \acro{fmu}[FMU]{Functional Mock-up Unit}
    \acro{fp}[FP]{Frame Pointer}
    \acro{fpu}[FPU]{Floating-Point Unit}
    \acro{fpga}[FPGA]{Field Programmable Gate Array}
    \acro{fss}[FSS]{Full-System Simulator}
    \acro{fvp}[FVP]{Fixed Virtual Platform}
    \acro{gcc}[GCC]{GNU Compiler Collection}
    \acro{gdb}[GDB]{GNU Debugger}
    \acro{gic}[GIC]{Generic Interrupt Controller}
    \acro{got}[GOT]{Global Offset Table}
    \acro{gpio}[GPIO]{General Purpose Input/Output}
    \acro{gpu}[GPU]{Graphics Processing Unit}
    \acro{gui}[GUI]{Graphical User Interface}
    \acro{hart}[hart]{hardware thread}
    \acro{hip}[\texttt{hip}]{Hypervisor Interrupt-Pending}
    \acro{hsm}[HSM]{Hart State Management}
    \acro{html}[HTML]{HyperText Markup Language}
    \acro{hw}[HW]{Hardware}
    \acro{i2c}[I$^{2}$C]{Inter-Integrated Circuit}
    \acro{ibm}[IBM]{International Business Machines}
    \acro{id}[ID]{identifier}
    \acro{ieee}[IEEE]{Institute of Electrical and Electronics Engineers}
    \acro{io}[I/O]{Input/Output}
    \acro{ioctl}[IOCTL]{Input and Output Control}
    \acro{iommu}[IOMMU]{Input-Output Memory Management Unit}
    \acro{iot}[IoT]{Intenet of Things}
    \acro{iova}[IOVA]{IO Virtual Address}
    \acrodefplural{iova}[IOVAs]{IO Virtual Addresses}
    \acro{ip}[IP]{Internet Protocol}
    \acro{ipi}[IPI]{Inter-Processor Interrupt}
    \acro{ipa}[IPA]{Intermediate Physical Address}
    \acrodefplural{ipa}[IPAs]{Intermediate Physical Addresses}
    \acro{ir}[IR]{Intermediate Representation}
    \acro{irq}[IRQ]{Interrupt Request}
    \acro{isa}[ISA]{Instruction-Set Architecture}
    \acro{isa-bus}[ISA]{Industry Standard Architecture}
    \acro{iss}[ISS]{Instruction-Set Simulator}
    \acro{jit}[JIT]{Just-In-Time}
    \acro{kvm}[KVM]{Kernel-based Virtual Machine}
    \acro{l4vecu}[L4 vECU]{Level~4 Virtual Electronic Control Unit}
    \acro{loc}[LOC]{line of code}
    \acroplural{loc}[LOC]{lines of code}
    \acro{lr}[LR]{Link Register}
    \acro{lt}[LT]{Loosely-Timed}
    \acro{mcdc}[MC/DC]{Modified Condition/Decision Coverage}
    \acro{mcu}[MCU]{Microcontroller Unit}
    \acro{mips}[MIPS]{Million Instructions Per Second}
    \acro{miso}[MISO]{Master Input Slave Output}
    \acro{mmio}[MMIO]{Memory-Mapped Input/Output}
    \acro{mmu}[MMU]{Memory Management Unit}
    \acro{mnist}[MNIST]{Modified National Institute of Standards and Technology}
    \acro{mosi}[MOSI]{Master Output Slave Input}
    \acro{msi}[MSI]{Message Signalled Interrupt}
    \acro{nas}[NAS]{\acs{nasa} Advanced Supercomputing}
    \acro{nasa}[NASA]{National Space Agency}
    \acro{nistt}[NISTT]{A Non-Intrusive SystemC-TLM 2.0 Tracing Tool}
    \acro{nn}[NN]{Neural Network}
    \acro{nop}[NOP]{No Operation}
    \acro{npb}[NPB]{\acs{nas} Parallel Benchmarks}
    \acro{nvdla}[NVDLA]{NVIDIA \acl*{dla}}
    \acro{openmp}[OpenMP]{Open Multi-Processing}
    \acro{os}[OS]{Operating System}
    \acro{pa}[PA]{Physical Address}
    \acrodefplural{pa}[PAs]{Physical Addresses}
    \acro{pc}[PC]{Program Counter}
    \acro{pccts}[PCCTS]{Purdue Compiler Construction Tool Set}
    \acro{pci}[PCI]{Peripheral Component Interconnect}
    \acro{pcie}[PCIe]{PCI Express}
    \acro{pid}[PID]{process ID}
    \acro{plic}[PLIC]{Platform-Level Interrupt Controller}
    \acro{plt}[PLT]{Procedure Linkage Table}
    \acro{pmu}[PMU]{Performance Monitoring Unit}
    \acro{pthread}[p\-thread]{\acs{posix} Thread}
    \acro{posix}[POSIX]{Portable Operating System Interface}
    \acro{pwm}[PWM]{Pulse Width Modulation}
    \acro{qemu}[QEMU]{Quick Emulator}
    \acro{ram}[RAM]{Random-Access Memory}
    \acro{risc}[RISC]{Reduced Instruction Set Computer}
    \acro{ror}[RoR]{RISC-V-on-RISC-V}
    \acro{rsp}[RSP]{Remote Serial Protocol}
    \acro{rtc}[RTC]{Real-Time Clock}
    \acro{rtf}[RTF]{Real-Time Factor}
    \acro{rtl}[RTL]{Register-Transfer Level}
    \acro{rtos}[RTOS]{real-time operating system}
    \acro{sata}[SATA]{Serial AT Attachment}
    \acro{sbi}[SBI]{Supervisor Binary Interface}
    \acro{sd}[SD]{Secure Digital}
    \acro{sdhci}[SDHCI]{\acs{sd} Host Controller Interface}
    \acro{simd}[SIMD]{Single Instruction, Multiple Data}
    \acro{smmu}[SMMU]{System Memory Management Unit}
    \acro{soc}[SoC]{System-on-a-Chip}
    \acrodefplural{soc}[SoCs]{Systems-on-Chips}
    \acro{sp}[SP]{Stack Pointer}
    \acro{spi}[SPI]{Serial Peripheral Interface}
    \acro{sql}[SQL]{Structured Query Language}
    \acro{ssd}[SSD]{Solid State Drive}
    \acro{sw}[SW]{Software}
    \acro{tb}[TB]{Translation Block}
    \acro{tcg}[TCG]{Tiny Code Generator}
    \acro{tcp}[TCP]{Transmission Control Protocol}
    \acro{td}[TD]{Temporal Decoupling}
    \acro{tfl}[TFLite]{TensorFlow Lite}
    \acro{tlm}[TLM]{Transaction-Level Modeling}
    \acro{tpu}[TPU]{Tensor Processing Unit}
    \acro{uart}[UART]{Universal Asynchronous Receiver/Transmitter}
    \acro{unix}[UNIX]{Uniplexed Information and Computing Service}
    \acro{va}[VA]{Virtual Address}
    \acrodefplural{va}[VAs]{Virtual Addresses}
    \acro{vcd}[VCD]{Value Change Dump}
    \acro{vcml}[VCML]{Virtual Components Modeling Library}
    \acro{vcpu}[vCPU]{virtual CPU}
    \acro{vfio}[VFIO]{Virtual Function I/O}
    \acro{vhart}[vhart]{virtual hart}
    \acro{vhe}[VHE]{Virtualization Host Extensions}
    \acro{viper}[VIPER]{Virtual Platform Explorer}
    \acro{vsp}[VSP]{VCML Session Protocol}
    \acro{vpci}[vPCI]{virtual PCI}
    \acro{vm}[VM]{Virtual Machine}
    \acro{vp}[VP]{Virtual Platform}
    \acro{vt-d}[VT-d]{Virtualization Technology for Directed I/O}
    \acro{wfi}[WFI]{Wait For Interrupt}
\end{acronym}

\definecolor{rwth}   {RGB}{  0  84 159}
\definecolor{rwth-75}{RGB}{ 64 127 183}
\definecolor{rwth-50}{RGB}{142 186 229}
\definecolor{rwth-25}{RGB}{199 221 242}
\definecolor{rwth-10}{RGB}{232 241 250}

\definecolor{black}   {RGB}{  0   0   0}
\definecolor{black-75}{RGB}{100 101 103}
\definecolor{black-50}{RGB}{156 158 159}
\definecolor{black-25}{RGB}{207 209 210}
\definecolor{black-10}{RGB}{236 237 237}

\definecolor{magenta}   {RGB}{227   0 102}
\definecolor{magenta-75}{RGB}{233  96 136}
\definecolor{magenta-50}{RGB}{241 158 177}
\definecolor{magenta-25}{RGB}{249 210 218}
\definecolor{magenta-10}{RGB}{253 238 240}

\definecolor{yellow}   {RGB}{255 237   0}
\definecolor{yellow-75}{RGB}{255 240  85}
\definecolor{yellow-50}{RGB}{255 245 155}
\definecolor{yellow-25}{RGB}{255 250 209}
\definecolor{yellow-10}{RGB}{255 253 238}

\definecolor{petrol}   {RGB}{  0  97 101}
\definecolor{petrol-75}{RGB}{ 45 127 131}
\definecolor{petrol-50}{RGB}{125 164 167}
\definecolor{petrol-25}{RGB}{191 208 209}
\definecolor{petrol-10}{RGB}{230 236 236}

\definecolor{turkis}   {RGB}{  0 152 161}
\definecolor{turkis-75}{RGB}{  0 177 183}
\definecolor{turkis-50}{RGB}{137 204 207}
\definecolor{turkis-25}{RGB}{202 231 231}
\definecolor{turkis-10}{RGB}{235 246 246}

\definecolor{grun}   {RGB}{ 87 171  39}
\definecolor{grun-75}{RGB}{141 192  96}
\definecolor{grun-50}{RGB}{184 214 152}
\definecolor{grun-25}{RGB}{221 235 206}
\definecolor{grun-10}{RGB}{242 247 236}

\definecolor{maigrun}   {RGB}{189 205   0}
\definecolor{maigrun-75}{RGB}{208 217  92}
\definecolor{maigrun-50}{RGB}{224 230 154}
\definecolor{maigrun-25}{RGB}{240 243 208}
\definecolor{maigrun-10}{RGB}{249 250 237}

\definecolor{orange}   {RGB}{246 168   0}
\definecolor{orange-75}{RGB}{250 190  80}
\definecolor{orange-50}{RGB}{253 212 143}
\definecolor{orange-25}{RGB}{254 234 201}
\definecolor{orange-10}{RGB}{255 247 234}

\definecolor{rot}   {RGB}{204   7  30}
\definecolor{rot-75}{RGB}{216  92  65}
\definecolor{rot-50}{RGB}{230 150 121}
\definecolor{rot-25}{RGB}{243 205 187}
\definecolor{rot-10}{RGB}{250 235 227}

\definecolor{bordeaux}   {RGB}{161  16  53}
\definecolor{bordeaux-75}{RGB}{182  82  86}
\definecolor{bordeaux-50}{RGB}{205 139 135}
\definecolor{bordeaux-25}{RGB}{229 197 192}
\definecolor{bordeaux-10}{RGB}{245 232 229}

\definecolor{lila}   {RGB}{122 111 172}
\definecolor{lila-75}{RGB}{155 145 193}
\definecolor{lila-50}{RGB}{188 181 215}
\definecolor{lila-25}{RGB}{222 218 235}
\definecolor{lila-10}{RGB}{242 240 247}

\definecolor{violett}   {RGB}{ 97  33  88}
\definecolor{violett-75}{RGB}{131  78 117}
\definecolor{violett-50}{RGB}{168 133 158}
\definecolor{violett-25}{RGB}{210 192 205}
\definecolor{violett-10}{RGB}{237 229 234}

\newcommand*\circled[1]{\tikz[baseline=(char.base)]{
    \node[shape=circle,draw,fill=white,inner sep=1pt] (char) {#1};}}

\tikzset{/csteps/fill color=white, /csteps/outer color=bordeaux-75, /csteps/inner color=black}

\title{Virtualized Multicore RISC-V-on-RISC-V\\Parallel Simulation with SystemC-TLM 2.0}

\newcommand{\hypername}{HypeRS\xspace}
\newcommand{\riscv}{\mbox{RISC-V}\xspace}

\author{
    \IEEEauthorblockN{%
        Nils Bosbach\IEEEauthorrefmark{1},
        Aurel Weinhold\IEEEauthorrefmark{1},
        Rebecca Pelke\IEEEauthorrefmark{1},
        Chiara Ghinami\IEEEauthorrefmark{1},
        Lukas Jünger\IEEEauthorrefmark{2},
        Rainer Leupers\IEEEauthorrefmark{1}
    }
    \IEEEauthorblockA{%
        \IEEEauthorrefmark{1}\textit{RWTH Aachen University}, Aachen, Germany\quad\quad\IEEEauthorrefmark{2}\textit{MachineWare GmbH}, Aachen, Germany\\
        \IEEEauthorrefmark{1}\{bosbach, weinhold, pelke, ghinami, leupers\}@ice.rwth-aachen.de\quad\quad
        \IEEEauthorrefmark{2}lukas@mwa.re
    }
}

\newcommand\copyrighttext{%
  \footnotesize \textcopyright \the\year{} IEEE. Personal use of this material is permitted. Permission from IEEE must be obtained for all other uses, including reprinting/republishing this material for advertising or promotional purposes, collecting new collected works for resale or redistribution to servers or lists, or reuse of any copyrighted component of this work in other works.}

\newcommand\copyrightnotice{%
    \backgroundsetup{opacity=1, scale=1, angle=0, contents={
            \color{black}%
            \begin{tikzpicture}[remember picture,overlay]%
                \node[anchor=south,yshift=10pt] at (current page.south) {\fbox{\parbox{\dimexpr0.75\textwidth-\fboxsep-\fboxrule\relax}{\copyrighttext}}};
                \node[anchor=north,yshift=-10pt,text=gray] at (current page.north) {\large PREPRINT - accepted by the \textit{Design and Verification Conference in Europe 2026 (DVCon Europe)}};
            \end{tikzpicture}%
        }%
    }%
    \BgThispage%
}
\maketitle
\copyrightnotice

\begin{abstract}
Due to the rising complexity of modern systems, early and comprehensive software testing is essential to ensure proper functioning and reduce time-to-market.
If the hardware is not yet available, software-based virtual platforms can be used as a development and test vehicle for the target software by simulating the underlying hardware.
When a virtual platform is run on a general-purpose machine, an instruction-set simulator translates the target software to the host's instruction set.

This translation overhead can be avoided if the architectures of the simulation host and the target match, e.g., if a \riscv system is simulated on a \riscv host.
Virtualization features of the simulation host allow the target software to execute natively in an isolated environment.
Whenever the target software interacts with hardware components, those accesses can be trapped by a hypervisor and handled by the simulated hardware.

In this work, we present a SystemC-based virtual CPU model for the \riscv architecture that interacts with our hypervisor \hypername.
We demonstrate that our model achieves speedups of up to \qty{10.8}{\texttimes} compared to instruction-set simulation with QEMU on an x86 machine, despite operating at a clock frequency that is \qty{3.3}{\texttimes} lower than that of the x86 machine.
\end{abstract}


\acresetall
\acused{cpu}
\acused{id}
\acused{qemu}
\acused{uart}

\section{Introduction}
\label{sec:introduction}
\begin{figure}
    \centering
    \begin{subfigure}[b]{0.39\linewidth}
        \centering
        \includegraphics{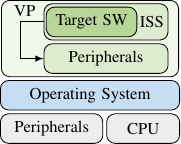}
        \caption{Traditional approach.}
        \label{fig:approach:iss}
    \end{subfigure}
    \begin{subfigure}[b]{0.59\linewidth}
        \centering
        \includegraphics{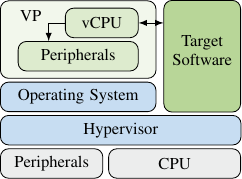}
        \caption{Native-execution approach.}
        \label{fig:approach:ror}
    \end{subfigure}
    \caption{Full-system-simulation approaches.}
    \label{fig:approach}
    \vspace{1em}
\end{figure}

Over the past few years, the complexity of embedded software has grown drastically.
As an example, in 2020, a car contained around \num{100}\,M~\acp{loc}.
This number has increased to \num{150}\,M~\acp{loc} today~\cite{charette_how_2021} and is projected to reach \num{300}\,M~\ac{loc} by 2030~\cite{unece_regulations_2020}.
Managing this complexity requires early verification to reduce development costs~\cite{boehm_software_1976}.
Virtual prototyping is a powerful methodology that enables development and testing of software before the hardware is available.
A \ac{vp}, also known as \textit{\ac{l4vecu}}, can execute the unmodified target\footnote{target: simulated architecture -- host: architecture executing the simulation} binary including the full software stack.
A widely adopted standard for virtual prototyping is SystemC with its \ac{tlm} extension~\cite{systemc-2023}.
One of the most complex components of a \ac{vp} is typically the \ac{cpu} model~\cite{bosbach_high-performance_2025}.
Therefore, optimizing the \ac{cpu} model is a key way to improve simulation performance.
As shown in \cref{fig:approach:iss}, modern simulators use an \ac{iss} inside the \ac{cpu} model to translate target instructions to host instructions (e.g., Armv8 to x86\_64)~\cite{bellard_qemu_2005,engblom_how_2023,junger_armv8_2023,junger_sim-v_2022}.

While the embedded market is currently dominated by Arm-based architectures, the open-standard \riscv \ac{isa} is gaining traction~\cite{kar_embedded_2026}.
It is predicted that every fourth processor on the global market will be \riscv-based by 2030~\cite{wilford_risc-v_2024}.
This rising interest in \riscv demands high-performance simulation techniques to develop and verify software for \riscv-based systems early in the development cycle.
Prior work has shown that virtualization-assisted native execution can achieve significant speedups for Arm-based systems~\cite{bosbach_high-performance_2025,junger_arm--arm_2020}.
The idea is to run the target software natively on the host in an isolated environment.
This environment is managed by a hypervisor that traps hardware accesses and sends them to the \ac{vp}.

For several reasons, this approach cannot be transferred to \riscv without additional handling.
For example, \riscv usually runs firmware at its highest privilege level, which the \ac{os} accesses through the \ac{sbi}.
\ac{sbi} calls of the guest \ac{os} must be trapped and emulated to ensure correct behavior.

This work transfers the approach to \riscv by using a custom hypervisor for virtual prototyping that gives the simulator greater control than commonly used hypervisors such as Linux's \ac{kvm}~\cite{kivity_kvm_2007}.
This enables seamless integration into a SystemC-\ac{tlm}-based \ac{vp} and allows the simulator to synchronize the virtualized hardware timer with the simulation time.
We present the following contributions:

\begin{itemize}
    \item \textbf{\hypername}: A \underline{\smash{Hype}}rvisor for \underline{\smash{R}}ISC-V \underline{\smash{S}}imulation that exposes \riscv virtualization features to a simulation model that can be used with a mainline Linux kernel.
    \item \textbf{SystemC-\ac{tlm}-based \ac{cpu} model}: A virtual model that couples target-software execution to SystemC time and handles accesses to hardware and privileged interfaces.
    \item \textbf{Parallel execution}: The integration into the open-source \ac{vcml}, enabling SystemC-compliant parallel execution.
\end{itemize}


\section{Background \& Related Work}
\label{sec:background}
Virtual prototyping has become an established methodology to enable early software development and system validation before physical hardware becomes available.
Depending on the use case, models of different abstraction levels are used.

Modern instruction-accurate simulators, such as the widely used \ac{qemu}, use \ac{dbt} to translate target instructions into host ones~\cite{bellard_qemu_2005,engblom_how_2023}.
For \ac{dbt}-based \ac{cpu} models, the largest overhead is typically caused by \ac{mmu} emulation and floating-point-instruction simulation~\cite{zurstrasen_floppyfloat_2025}.
In particular, \ac{mmu} emulation accounts for roughly \qty{50}{\percent} of \ac{qemu}'s execution time~\cite{bellard_qemu_2005}.

To reduce these costs, virtualization features can eliminate instruction translation and \ac{mmu} emulation when the host and target share the same \ac{isa}.
Previous work has demonstrated this approach on Arm-based systems, achieving \qty{10}{\texttimes} to \qty{100}{\texttimes} speedups by using hardware virtualization extensions~\cite{bosbach_high-performance_2025,junger_arm--arm_2020}.
The virtualization extensions allow the hypervisor to run the target software natively on the host machine while trapping events that require simulation, such as accesses to virtualized hardware.
In practice, this role is often filled by \ac{kvm}~\cite{kivity_kvm_2007}.
Prior work has shown that \ac{kvm} handles many traps internally instead of forwarding them to the simulation model.
This limits the information for coupling execution to simulation time and therefore requires hypervisor modifications~\cite{bosbach_high-performance_2025}.

However, in the Arm architecture, the hypervisor operates at a higher privilege level than the \ac{os}~\cite{arm_ltd_arm_2024}.
This architectural requirement means the hypervisor must be loaded during the host system's boot process, making it impossible to deploy a simulation-specific hypervisor at runtime.
A custom hypervisor would require modifying the host system's boot process, introducing maintenance overhead and potentially violating security policies.
Consequently, prior Arm-based work either requires boot-process modifications or accepts limitations at runtime when an unmodified hypervisor like \ac{kvm} is used~\cite{bosbach_high-performance_2025}.

\riscv's architecture presents a fundamentally different opportunity.
Rather than enforcing a privilege hierarchy between hypervisor and \ac{os}, \riscv places both at the same privilege level~\cite{waterman_risc-v_2025}.
This design choice enables loading a custom hypervisor at runtime as a kernel module without requiring any modifications to the host system or boot process.
It simplifies the use of a custom hypervisor to address the limitations of \ac{kvm} that were identified in prior work~\cite{bosbach_high-performance_2025}.
In the following, we discuss the limitations of \ac{kvm}.

\textbf{Simulation-time coupling:}
A key feature of SystemC is its virtual simulation time which is advanced after a simulation step is completed~\cite{systemc-2023}.
When target software is executed natively on the host, it is executed at real time.
A critical requirement for SystemC-based simulation is tight synchronization between the target software's view of time and the simulation time.
This includes synchronization of virtualized timers and the simulation time, which is limited with \ac{kvm}~\cite{bosbach_high-performance_2025}.

\textbf{Hardware-hint exploitation:}
Arm and \riscv include a \ac{wfi} instruction for idle loops that suspends a \ac{cpu} core until an interrupt occurs~\cite{waterman_risc-v_2025}.
When the simulator is aware of \ac{wfi} execution, it can suspend core simulation, reducing unnecessary computation and improving overall performance.
However, \ac{kvm} handles \ac{wfi} internally without exposing this information, preventing simulators from exploiting this optimization opportunity~\cite{bosbach_high-performance_2025}.

\section{\riscv Virtualization}
\label{sec:riscv-virt}

In this section, basic principles of the \riscv architecture are explained.
The privileged \riscv architecture features three privilege levels; \textit{User (U) mode}, \textit{Supervisor (S) mode}, and \textit{Machine (M) mode}.
User-space software is executed in the least privileged level, U-mode.
In S-mode, the \ac{os} is executed.
In the highest privilege level, M-mode, the \riscv firmware runs.
To switch between privilege levels, the \ac{ecall} and the return instructions SRET and MRET are available, which cause a change to a higher or lower level.

Software running in S-mode, usually an \ac{os}, has access to the \ac{sbi}.
The \ac{sbi} is a standardized interface that is normally implemented by the firmware running in M-mode that exposes higher-privileged services~\cite{dabbelt_risc-v_2024}.
Functionalities of the \ac{sbi} are grouped into \textit{extensions}, which contain one or more \textit{functions}.
For this work, the \ac{sbi} extensions \textit{timer}, \textit{\ac{ipi}}, and \textit{\ac{hsm}} are relevant.

\textbf{Timer}:
The timer extension can be used to program a timer that sends an interrupt to the \ac{hart} when it elapses.
The term \textit{\ac{hart}} refers to a core of a \riscv \ac{cpu}.

\textbf{\ac{ipi}}:
The \ac{ipi} extension features a function to send a software interrupt to one or more specified \acp{hart} of the \ac{cpu}.

\textbf{\ac{hsm}}:
The \ac{hsm} extension contains functions to start, stop, or suspend a \ac{hart}.
During the boot process of a multicore \ac{cpu}, this extension is required.
When a \riscv system boots, all \acp{hart} first start the firmware in M-mode, which performs a basic setup.
Then, a single \ac{hart} is selected by the firmware to perform the boot process of the \ac{os}.
The other \acp{hart} remain in the firmware.
Once the boot process requires other \acp{hart} to continue, the \textit{hart start} function can be called by the \ac{os} running on the \ac{hart} that performs the boot process.
This call releases a \ac{hart} that starts the execution of S-mode software at an address that is passed as a parameter.

\begin{figure}[!t]
    \centering
    \includegraphics{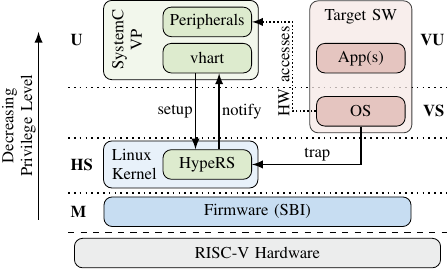}
    \caption{\riscv host with H extension executing our \ac{vp} model.}
    \label{fig:vcpu}
\end{figure}

When a \riscv system implements the H extension, additional privilege levels exist as shown in \cref{fig:vcpu}.
The S-mode contains additional hypervisor registers and is called \textit{HS}.
To run guest software in a virtualized environment, the \textit{VS} and \textit{VU} modes are added.
They serve as S-mode and U-mode for guest software.
Certain events that occur in VS-mode are trapped and cause a transition to the hypervisor running in HS-mode.
An example is the \ac{ecall} instruction.
While an \ac{ecall} instruction in HS-mode leads to an \ac{sbi} function call, an \ac{ecall} instruction of the guest \ac{os} in VS-mode causes a transition to HS-mode.
The hypervisor running in HS-mode then needs to emulate the \ac{sbi} call.

\begin{figure}[!t]
    \centering
    \includegraphics{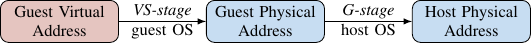}
    \vspace*{-3pt}
    \caption{Two-stage address translation.}
    \label{fig:mmu}
\end{figure}

The hypervisor extension implements a two-stage address translation when running in VS- or VU-mode, as shown in \cref{fig:mmu}.
When software running in VS-mode enables the \ac{mmu}, all addresses are guest-virtual addresses.
The \textit{VS-stage} translation is controlled by the page tables that VS-mode software sets up.
It translates guest-virtual addresses to guest-physical addresses.
The \textit{G-stage} translation, which is set up by the hypervisor, then translates guest-physical addresses to host physical addresses.
The G-stage translation is used to control the guest software's view of the physical address space.
When the target software tries to access a guest-physical address that is not mapped, the access is trapped and can be handled by the hypervisor, e.g., to emulate peripheral accesses.

\section{Approach}
\label{sec:approach}
As presented in \cref{sec:background}, it is evident that virtualization-based \ac{cpu} models can achieve significantly higher performance than traditional \ac{iss}-based approaches.
Related work has shown that \ac{kvm} only provides limited functionality for building SystemC-based simulation models~\cite{bosbach_high-performance_2025}.
Necessary modifications in \ac{kvm} are impractical due to increased maintenance overhead and security concerns.
However, in the case of \riscv, the hypervisor and the host \ac{os} operate at the same privilege level, which allows the implementation of a hypervisor as a kernel module.
This allows our \ac{kvm}-inspired hypervisor \hypername to be used with a mainline Linux kernel.

\cref{fig:vcpu} visualizes how we use \hypername to build a \ac{vhart} model for integration into a SystemC-\ac{tlm}-based \ac{vp}.
Such a \ac{vp}, typically composed of one or more \acp{vhart}, peripherals, memory models, and buses, runs as a user-space process in U-mode of the \riscv host.
Each \ac{vhart} interacts with \hypername through \ac{ioctl} calls.

At the start of the simulation, the memory model's \ac{dmi} pointer is obtained via a \ac{tlm} transaction.
This pointer gives raw access to the memory of the simulated system.
The \ac{vhart} model then instructs \hypername to configure the G-stage translation so that guest-physical addresses are mapped to the physical memory region referenced by the memory model's \ac{dmi} pointer.
This enables native, low-overhead access to the memory of the \ac{vp}.

\subsection{Simulation-Time Synchronization}
\label{sec:approach:stime}
When the SystemC kernel schedules the \texttt{SC\_THREAD} of the \ac{vhart} model, it first determines the maximum execution window.
In SystemC, \textit{temporal decoupling} allows threads to run ahead of global simulation time, trading accuracy for performance.
The \textit{quantum} parameter defines the maximum virtual time a thread may advance before synchronizing~\cite{zurstrasen_optimal_2024,zurstrasen_art_2025}.
This temporal decoupling presents a key challenge: the virtualized hardware timer must remain tightly coupled to SystemC time to ensure correct behavior and prevent guest software from observing inconsistent timing.

Based on the quantum, the \ac{vhart} calculates its maximum execution time.
A software-based watchdog timer is programmed to trigger once this time expires.
When the watchdog fires, it forces the \ac{vhart} to exit from target software execution.

\begin{figure}[!t]
    \centering
    \includegraphics{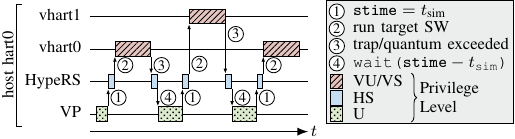}
    \caption{Simulation sequence of a dual-core \ac{vp}.}
    \label{fig:sched}
    \vspace{1em}
\end{figure}

A typical simulation sequence of a \ac{vp} that consists of two \acp{vhart} is sketched in \cref{fig:sched}.
After the watchdog has been set up, \hypername is called to update the \texttt{stime} register with the current simulation time $t_\text{sim}$ \circled{1} and start the execution of the target software \circled{2}.
The \texttt{stime} register is a virtualized time register that is accessible in VS-mode.
It is incremented in hardware and used by the target software to get the number of ticks since the boot of the \ac{vhart}.

When an action of the target software is trapped, such as an \ac{sbi} call, a \ac{mmio} access, or a \ac{wfi} instruction, or when a watchdog timer expires, control is transferred back to \hypername \circled{3}.
\hypername informs the \ac{vhart} model about the exit and its cause.
Since the \ac{vhart} model is ahead of simulation time, it first fetches the current value of the \texttt{stime} register and calls \texttt{wait(stime-$t_\text{sim}$)} to synchronize with the simulation time \circled{4}.
Once synchronization is achieved, the \ac{vhart} model handles the exit cause.

When SystemC schedules the \texttt{SC\_THREAD} of the second \ac{vhart}, the same procedure is repeated.
Here, the importance of synchronizing the \texttt{stime} register with the simulation time becomes evident.
First, since a traditional SystemC simulation is sequential, wall-clock time elapses between two \ac{vhart} execution windows.
To ensure correct simulation behavior, the \texttt{stime} register must hold the same value it had when the \ac{vhart} last stopped execution.
This ensures that no time has passed from the target-software's view.
Second, multiple \acp{vhart} may be simulated by a single host \ac{hart}.
For example, after the first \ac{vhart} simulated the time window $[0, t_0]$, the second \ac{vhart} simulates its window $[0, t_1]$.
In this case, the \texttt{stime} register must be reset to $0$ before the second \ac{vhart} begins execution.

\subsection{\acs{sbi} Emulation}
\label{sec:approach:sbi}
The \ac{sbi} grants S-mode software access to privileged operations such as timer programming, \ac{ipi} signaling, and \ac{hart} starting and suspending (see \cref{sec:riscv-virt}).
In a virtualized setting, \ac{sbi} calls are trapped and forwarded to the \ac{vhart} model by \hypername.
Our \ac{vhart} model fully emulates the \ac{sbi} behavior within the SystemC environment. 
In this work, we adhere to the \ac{sbi}~1.0 specification~\cite{dabbelt_risc-v_2024}.
Next, we describe how the \ac{vhart} model emulates the most relevant \ac{sbi} calls.

\textbf{Timer -- Set Timer}:
The \textit{set timer} function from the \textit{timer} extension is used to program a timer that generates an interrupt when it expires.
The call receives the target timestamp as a parameter, indicating when the interrupt should be raised.
In our implementation, this functionality is modeled using a SystemC event.
A SystemC method is made sensitive to this event, so SystemC automatically invokes it when the event is triggered.
The method then communicates with \hypername to inject the timer interrupt into the guest environment.

\begin{lstlisting}[float=t, caption={Inter-\acs{vhart} communication interface \texttt{ihc\_if}.\vspace{1em}}, label=lst:ihcif]
virtual void ipi();
virtual void start(u64 pc, u64 id, u64 a1);
\end{lstlisting}

\textbf{\acs{ipi} -- Send \acs{ipi}}:
An \ac{ipi} is a software-based interrupt that is sent to a \ac{hart}.
\acp{ipi} are primarily used to synchronize multiple harts of a \ac{cpu}, e.g., by the task scheduler of the \ac{os}.
To enable direct communication between \acp{vhart}, the \ac{vhart} class implements the inter-\ac{vhart} communication interface \texttt{ihc\_if}, as illustrated in \cref{lst:ihcif}.
Each \ac{vhart} maintains a list of pointers to the \texttt{ihc\_if} instances of the \acp{vhart} within the same \ac{cpu}, which is used for communication.

When a \textit{send \ac{ipi}} \ac{sbi} call is invoked, the identifiers of the target \acp{vhart} are passed as parameters.
The \texttt{ipi} function of the corresponding interface is called, which interacts with \hypername to inject a software interrupt into the guest.

\textbf{\acs{hsm} -- Hart Start}:
After the startup of a \riscv system, the firmware releases only a single \ac{hart} to perform the boot process of the \ac{os} while the remaining \acp{hart} remain suspended (see \cref{sec:riscv-virt}).
In our model, if multiple \acp{vhart} are available within a \ac{cpu}, only the \ac{vhart} with \ac{id} \num{0} is initially simulated.
Since the guest firmware is not executed directly but emulated by the \ac{vhart} model, this behavior is required to mimic the correct initialization procedure.
Non-zero-\ac{id} \acp{vhart} wait on a SystemC event in their simulation \texttt{SC\_THREAD}s and therefore do not consume simulation time until started.

When the boot process of the \ac{vhart} with \ac{id} \num{0} reaches the stage where other \acp{vhart} must be started, the \ac{os} issues the \textit{hart start} \ac{sbi} call.
Upon receiving this request, the \ac{vhart} model invokes the \texttt{start} function of the corresponding \texttt{ihc\_if} interface (see \cref{lst:ihcif}) to start the targeted \ac{vhart}.
The targeted \ac{vhart} notifies the associated SystemC event, which releases the suspended core, allowing it to be scheduled for simulation.

\subsection{SystemC Integration}
For SystemC integration, we use the open-source library \ac{vcml}~\cite{machineware_machineware-gmbhvcml_2024}.
\ac{vcml} provides a wrapper class for processor cores with predefined \ac{tlm} sockets for memory accesses and interrupt reception.
In addition, it offers a parallel execution mode that offloads the simulation of each \ac{cpu} core to a dedicated \ac{pthread} on the host~\cite{bosbach_towards_2024}.
To use this mode, we must ensure that all functions of the \ac{vhart} model are thread-safe and that communication with other models is only done in the \ac{pthread} that runs the SystemC kernel.

The SystemC environment also enables efficient handling of \ac{wfi} instructions, which are typically used in the \ac{os} idle loop.
We exploit \ac{wfi} as a hint that the \ac{vhart} does not need to be simulated until an interrupt occurs.
For the implementation, a SystemC event is used.
When the target software executes a \ac{wfi} instruction, the instruction is trapped, and the \ac{vhart} is notified by \hypername (see \cref{fig:sched}).
The simulation \texttt{SC\_THREAD} of the \ac{vhart} then waits on the interrupt SystemC event, which is triggered whenever an interrupt is signaled.
This approach reduces the resource usage of the host by avoiding the simulation of idling \acp{vhart}.

\section{Results}
\label{sec:results}

\begin{figure}
    \centering
    \includegraphics{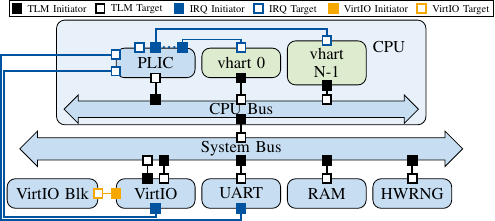}
    \caption{\acs*{ror} \acs{vp}.}
    \label{fig:vp}
\end{figure}

Based on our \ac{vhart} model and components provided by \ac{vcml}, we constructed the \ac{ror} \ac{vp} as shown in \cref{fig:vp}.
The \ac{cpu} model includes a configurable number of \acp{vhart} and a \ac{plic} for managing external interrupts.
A \ac{uart} device is integrated to support terminal interaction.
In addition, a VirtIO controller is connected to a VirtIO block device to provide access to a virtual disk image that holds the filesystem.

To evaluate the performance of our approach for early \riscv software development and testing, we reconstructed the same \ac{vp} using the SIM-V~\cite{junger_sim-v_2022} \ac{iss} in place of our \ac{vhart} model and compared both approaches against \ac{qemu} 8.2.2~\cite{bellard_qemu_2005} as a widely used alternative.
To approximate comparable timing behavior, we use \ac{qemu}'s \textit{icount} mode.
This mode introduces a virtual time derived from the number of executed instructions, which is comparable to the timing model of a SystemC simulation.
All three options address the same problem of modeling a \riscv system for early software development and testing.
\ac{ror} requires \riscv hardware, while SIM-V and \ac{qemu} run on traditional x86 machines.
Among them, SIM-V is SystemC-based, whereas \ac{qemu} is not.
The reconstructed SIM-V \ac{vp} is the closest methodological baseline.
It uses the same structure, but it runs on an x86 host using an \ac{iss}.

Across all three \acp{vp}, we boot the same Buildroot-based~\cite{buildrootorg_buildrootorg_2024} Linux image and execute the \textit{CoreMark}~\cite{gal-on_exploring_2012}, \textit{Dhrystone}~\cite{weicker_dhrystone_1988}, \textit{CoreMark-Pro}~\cite{eembc_coremark-pro_2015}, and \textit{Whetstone}~\cite{wichmann_statistics_1970} benchmarks.
We measure the wall-clock execution time of all benchmarks.
The \ac{ror} \ac{vp} is executed on a \textit{HiFive Premier P550} quad-core \ac{cpu} with a \num{13}-stage pipeline at \qty{1.4}{\giga\hertz}.
SIM-V and \ac{qemu} run on an \textit{AMD Ryzen 9 3900X} \num{12}-core \ac{cpu} featuring a \num{19}-stage pipeline and a maximum clock frequency of \qty{4.6}{\giga\hertz}.
The x86 \ac{cpu} provides an L2 cache that is twice as large and an L3 cache that is eight times as large as that of the \riscv \ac{cpu}.
Although comparing native \riscv execution against x86-based instruction translation is not perfectly symmetric, it reflects the practical scenario for \riscv developers who may not have access to \riscv hardware and would otherwise use an \ac{iss} on an x86-based machine.
The SystemC-based \acp{vp} (\ac{ror} \ac{vp} and SIM-V) run all benchmarks with and without parallel execution using quantum values of \qty{10}{\micro\second}, \qty{100}{\micro\second}, \qty{1}{\milli\second}, and \qty{10}{\milli\second}.
The successful Linux boot and execution of diverse workloads across single- and multi-core configurations demonstrate correct synchronization and \ac{sbi} emulation.

\begin{figure}[!t]
    \centering
    \includegraphics{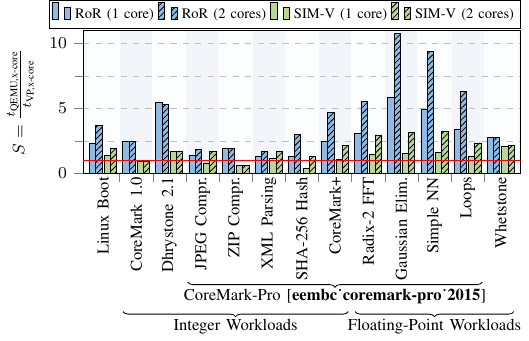}
    \vspace{-1em}
    \caption{Speedup compared to \acs{qemu} (red line).}
    \label{fig:speedup}
\end{figure}

\cref{fig:speedup} presents the maximum speedup $S$ (corresponding to the best-tested quantum value) of all benchmarks compared to execution in \ac{qemu}.
Across all benchmarks, the \ac{ror} \ac{vp} outperforms \ac{qemu} despite the \riscv host running at \qty{3.3}{\texttimes} lower clock frequency.
The highest speedup of \qty{10.8}{\texttimes} occurs for Gaussian Elimination on a dual-core \ac{vp}, while the lowest speedup, \qty{1.3}{\texttimes}, is for XML-Parsing on a single-core \ac{vp}.

The dual-core \ac{vp} generally achieves higher speedups than the single-core \ac{vp}, particularly for multi-threaded workloads.
There, the parallel execution of the \acp{vhart} allows the target software to utilize both cores, while the single-core \ac{vp} must simulate the workload sequentially.
In general, benchmarks with floating-point workloads exhibit larger speedups than integer-based benchmarks.
This is due to the additional overhead associated with floating-point simulation in an \ac{iss}~\cite{zurstrasen_efficient_2023}.
Our \ac{vhart} model executes floating-point operations natively on the host's \ac{fpu}, avoiding this overhead.

\begin{figure}[!t]
    \centering
    \begin{subfigure}[b]{0.49\linewidth}
        \includegraphics{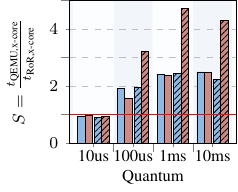}
        \vspace{-0.5em}
        \caption{CoreMark+.}
        \label{fig:speedup_async_quantum:coremarkp}
    \end{subfigure}
    \begin{subfigure}[b]{0.49\linewidth}
        \includegraphics{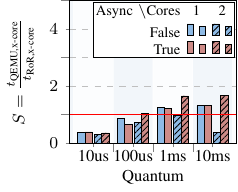}
        \vspace{-0.5em}
        \caption{XML parsing.}
        \label{fig:speedup_async_quantum:xml}
    \end{subfigure}
    \caption{Influence of the quantum on the speedup.}
    \label{fig:speedup_async_quantum}
\end{figure}

\cref{fig:speedup_async_quantum} illustrates the impact of the quantum on simulation performance for two benchmarks, comparing sequential (Async = False) and parallel (Async = True) execution of the cores.
The quantum defines the maximum interval during which the target software can execute without simulation-time synchronization (see \cref{fig:sched}).
Since synchronization requires context switching and introduces overhead, smaller quantum values can result in reduced performance~\cite{zurstrasen_optimal_2024}.

The effectiveness of parallel execution depends on both the workload characteristics and the quantum size.
In general, performance gains are greater for larger quanta and for workloads that involve multiple threads with minimal synchronization overhead.
Single-core \acp{vp} do not benefit from parallelization when all remaining models must only be simulated on access by a \ac{vhart}, because no other work is left to run concurrently.
This is the case for all peripherals of the \ac{ror} \ac{vp}.
These observations are consistent with previous studies~\cite{bosbach_high-performance_2025,bosbach_towards_2024}.

\begin{figure}[!b]
    \centering
    \includegraphics{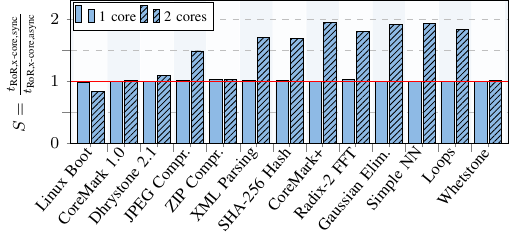}
    \caption{Speedup of parallelized \acs{ror}-\ac{vp}.}
    \label{fig:speedup_async}
\end{figure}

The impact of parallel \ac{vhart} execution on the performance is further illustrated in \cref{fig:speedup_async}.
The bars represent the speedup achieved by executing \acp{vhart} in parallel compared to a traditional sequential SystemC simulation.
As expected, single-core \acp{vp} do not benefit from parallel execution, whereas dual-core \acp{vp} demonstrate significant speedups for many benchmarks.

For \ac{mmio}-intensive, sequential benchmarks, such as the Linux boot, parallel execution can lead to slowdowns.
This is because \ac{mmio} accesses must be performed in the main SystemC thread, introducing additional synchronization overhead when \acp{vhart} are simulated in dedicated threads.
Other single-threaded benchmarks that are not \ac{mmio}-heavy, such as CoreMark 1.0 or Whetstone, show similar execution times regardless of whether parallel execution is enabled.
In a dual-core setup running a single-threaded benchmark, one \ac{vhart} typically enters idle mode by executing a \ac{wfi} instruction, so no simulation is required.
Trapping the \ac{wfi} instruction allows single-threaded benchmarks to run on a dual-core \ac{vp} with an efficiency comparable to that of a single-core \ac{vp}.

When parallel simulation is disabled, multi-threaded benchmarks, such as CoreMark+, often require a longer execution time on a dual-core \ac{vp} than on a single-core \ac{vp}.
This is because a single host \ac{pthread} is used for simulation, while the target workload is divided into multiple software threads that must be simulated sequentially by the \ac{vp}.
In such cases, parallel simulation of \acp{vhart} can restore performance gains.
As shown in \cref{fig:speedup_async}, some benchmarks achieve nearly the optimal speedup of \qty{2}{\texttimes} on a dual-core \ac{vp}.

\begin{figure}[!t]
    \centering
    \includegraphics{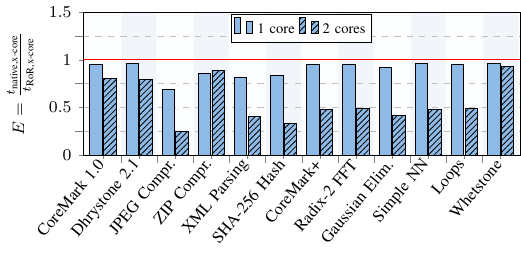}
    \caption{RoR-VP efficiency compared to native execution.}
    \label{fig:efficiency}
    \vspace{9px}
\end{figure}

While the target software executes natively on the host within a virtual environment in VU-mode, our approach incurs overhead compared to native execution in U-mode.
This overhead arises from trapped instructions, as well as context switches between VS-mode (for target software \ac{os} execution), HS-mode (for \hypername execution), and U-mode (for \ac{vhart} and other model simulations, see \cref{sec:approach}).
To quantify this overhead, all benchmarks were executed natively on the \riscv host machine.
This is possible because all benchmarks, aside from the Linux boot, are user-space executables that run in a Linux-based environment and do not require any special peripherals.
Therefore, we can directly execute them in the host's native Linux environment.
The efficiency $E$ is the ratio of the native execution time to the execution time required by the \ac{ror} \ac{vp}.
\cref{fig:efficiency} shows the maximum achieved efficiency based on the best-tested quantum value.

In the single-core setup, most benchmarks approach native execution speed, with Dhrystone achieving the highest efficiency of \qty{96.4}{\percent}.
This near-native efficiency demonstrates that the overhead introduced by the hypervisor, context switches, and time synchronization is minimal.
Benchmarks that are predominantly sequential, such as CoreMark, Dhrystone, and Whetstone, achieve similar efficiency on the dual-core \ac{vp}.
As shown in \cref{fig:speedup_async}, these workloads only use a single \ac{vhart}, while the other one remains idle and is not simulated.
For parallel workloads such as CoreMark+, native execution benefits more from multiple target-software threads than the \ac{ror} \ac{vp} does.
In the \ac{ror} \ac{vp}, running these workloads across multiple threads introduces synchronization overhead.

\begin{figure}[!t]
    \centering
    \includegraphics{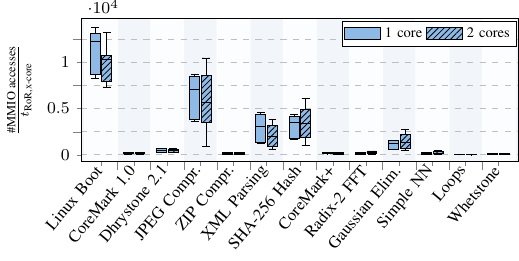}
    \caption{MMIO-access rates in the \ac{ror} \ac{vp}.}
    \label{fig:mmio_exit}
    \vspace{9px}
\end{figure}

Another source of overhead is illustrated in \cref{fig:mmio_exit}, which shows the \ac{mmio}-exit rates for the different benchmarks.
\ac{mmio} accesses must be handled by the \ac{vp}, requiring the suspension of target-software execution while the \ac{vhart} model processes the access (see \cref{sec:approach}).
The Linux boot process exhibits the highest \ac{mmio}-exit rate among the tested benchmarks, primarily due to peripheral configuration.
Other \ac{mmio}-intensive workloads, such as JPEG compression or SHA-256 hash calculations, achieve lower efficiency compared to benchmarks with fewer \ac{mmio} accesses, such as Whetstone.

The results demonstrate that our \ac{ror} \ac{vp} is capable of booting Linux and executing state-of-the-art benchmarks.
Enabling parallel execution of multiple \acp{vhart} further improves the performance of multicore \acp{vp}.

\section{Conclusion \& Future Work}
\label{sec:conclusion}
\vspace{6pt}
We presented a virtualization-based \riscv \ac{cpu} model that integrates seamlessly into SystemC simulations to simulate diverse hardware setups.
The novelty of this work is the use of \riscv's hypervisor extension to create a SystemC model that leverages \riscv-specific virtualization, \ac{sbi} emulation, and SystemC time control.
The high speedups achieved are enabled by avoiding instruction translation, utilizing the host's \ac{fpu}, and employing hardware-based second-level address translation instead of costly \ac{mmu} emulation.

The design of \riscv allows a hypervisor to execute at the same privilege level as the \ac{os}, enabling the creation of a hypervisor as a Linux kernel module.
This crucial feature allows us to deploy our custom hypervisor \hypername alongside a mainline Linux kernel, addressing challenges that previous work encountered with \ac{kvm}.
We further demonstrate how hardware counters and timers can be precisely synchronized with simulation time, and how emulation of the \riscv \ac{sbi} can be fully integrated into SystemC simulations.

Simulation results indicate that our \riscv model is a promising solution for high-performance virtual prototyping.
Our model achieves up to \qty{10.8}{\texttimes} higher performance than the state-of-the-art \ac{qemu} \ac{iss}, despite our \riscv host running at a \qty{3.3}{\texttimes} lower clock frequency and having less cache memory available than the x86 machine used for comparison.
Compared to native execution on the \riscv host without a \ac{vp}, our model reaches an efficiency of up to \qty{96.4}{\percent}, while still allowing the simulation of custom hardware setups.

While our approach requires \riscv hardware, this limitation becomes increasingly practical as \riscv processor adoption accelerates globally.
For early-stage \riscv software development, this virtualization-based approach enables developers to iterate and verify complex software on diverse virtual platform configurations before physical hardware variants are available.
With advances in \riscv hardware and broader ecosystem maturity, this approach will benefit directly from further improvements in speed and accessibility.

For future work, the \ac{vhart} model can be extended to support additional standardized or custom extensions.
Currently, it supports all extensions supported by the host.
To model custom extensions, instructions belonging to those extensions could be trapped and emulated by the \ac{vhart}.

\cleardoublepage

\balance
\printbibliography

\end{document}